\documentclass[a4paper, amsfonts, amssymb, amsmath, reprint, showkeys, nofootinbib, twoside]{revtex4-1}
\usepackage{siunitx}
\usepackage[english]{babel}
\usepackage[utf8]{inputenc}
\usepackage[colorinlistoftodos, color=green!40, prependcaption]{todonotes}
\usepackage{amsthm}
\usepackage{mathtools}
\usepackage{physics}
\usepackage{xcolor}
\usepackage{graphicx}
\usepackage[left=23mm,right=13mm,top=35mm,columnsep=15pt]{geometry} 
\usepackage{adjustbox}
\usepackage{placeins}
\usepackage[T1]{fontenc}
\usepackage{lipsum}
\usepackage{csquotes}
\usepackage{booktabs}
\graphicspath{{./sections/Supporting_files/}}
\usepackage{needspace}
\usepackage[pdftex, pdftitle={Article}, pdfauthor={Author}]{hyperref} 
\begin{document}
\title{Design of a Flat-to-Vortex Beam Transformer with Strong Space Charge and Measurement of Angular Momentum}

\author{S. Bernal}
    \email[Correspondence email address: ]{sabern@umd.edu}
    \author{D. Abell}
    \author{B. Beaudoin}
    \author{M. Berm\'udez}
    \author{I. Haber}
    \author{L.~Pocher}
    \author{N. Price}
    \author{D. Sutter}
    \author{V. Tembo}
    \author{S. Wang}
    \author{T. Antonsen}
    \author{P. O'Shea}
    
    \affiliation{IREAP, University of Maryland, College Park, MD, USA}
    \thanks{Work supported by the U.S. Department of Energy, Office of High Energy and Nuclear Physics, under contract number DE-SC0022009.}

\date{\today} 

\begin{abstract}
We report on the production of angular momentum dominated beams in a scaled, low-energy beam symmetric adapter for a flat-to-vortex transformation. We describe a lattice design based on the combination of a classical matrix code (TRACE 3-D), a particle-in-cell code (WARP), insights from generalized moment equations, and an empirically constructed initial beam particle distribution. The measured angular momentum agrees with basic theory, while calculated laminarity parameters display asymmetric space charge effects. The paper is a revised and expanded version of \cite{bernal-etal25}.
\end{abstract}

\keywords{angular momentum, space charge, electron beam}

\maketitle

\section{Introduction} \label{Introduction}
The manipulation and control of phase space of charged particle
beams is an active area of research in the science
and technology of particle accelerators and related devices.
An important example is the transformation of angular-momentum-
dominated beams (“vortex" beams) into flat beams and vice versa. These beam transformers find applications
in electron cooling of hadron beams, linear colliders, and space charge compensation, among others. Typically,
in a round-to-flat transformer (RTF), an electron beam is generated in a photocathode that is immersed in a strong axial field (0.5 – 200 kG), accelerated to 10 – 500 MeV and
then passed through a triplet of skew quadrupoles to remove the coupling between space and velocity coordinates. The flat beam that results normally has a high emittance ratio, of
the order of 100:1 (horizontal to vertical).

Interestingly, the optics of high-energy, high \textit{B}-field, beam
transformers can be scaled to low-energy, low \textit{B}-field systems,
which allow parametric studies under much less stringent experiment conditions of safety and implementation.
Naturally, space charge may become an important factor
in the low-energy system. At the University of Maryland
Long-Solenoid Experiment (LSE), we are investigating the
detailed beam dynamics in a FTR transformer with the parameters
summarized in Table 1.

The key parameter for the FTR design is the Larmor $\beta$ function, or $\beta_L$ (Table 1); it corresponds to the inverse of the focusing constant of a matched solenoid following the FTR triplet, for \textit{zero} beam current. Furthermore, $\beta_L$ sets a \textit{length scale} for the FTR, 0.3 m in our case \cite{Burov-Danilov1998}.
The tabulated effective emittances for the flat beam are 4RMS, unnormalized values. These emittances are obtained with a 10:1 mm (horizontal:vertical) slit housed in the chamber that follows the two short solenoids, as shown in Fig.~1. The slit intercepts a 19 mA round beam that is focused to near a beam waist by the solenoids. The average angular momentum is normalized with the linear momentum $p_z$. The 2RMS beam radius at the solenoid includes the effect of direct space charge, obtained from smooth-approximation calculations discussed below. The laminarity parameters measure the ratio of space charge to emittance terms in the $X-Y$ coupled Kapchinskij–Vladimirskij (K-V) envelope equations \cite{Reiser2008}.

\vspace{-0.5cm}
\begin{table}[!hbt]
   \centering
   \caption{Basic Parameters for Beam Transformer}
   \begin{tabular}{lc}
       \toprule
       \textbf{Parameter}  & \textbf{LSE FTR} \\
       \midrule
        Energy                        & \SI{5}{keV} \\ 
        Magnetic Rigidity, $B\rho$    & 2.39$\times 10^{-4}$ \rm{Tm} \\ 
        Magnetic Field, $B_S$         & \SI{15}{G}, at solenoid\\ 
        $\beta_L=2(B\rho)/B_S$        & \SI{0.319}{m} \\
        Charge                        & \SI{0.049}{nC} \\
        Peak Current (Slit 1)         & \SI{0.49}{mA} \\
        Beam Perveance, $K$           & 2.1 $\times 10^{-5}$ \\
        2RMS Beam Radius @ Solenoid   & \SI{2.3}{mm} \\
        Flat Beam Eff. Emitt., $(\varepsilon_X, \varepsilon_Y)$ & (23.2, 2.23)\ \SI{}{\micro\meter} \\
        Norm. Avg. Angular Momentum   & $\varepsilon_X-\varepsilon_Y=\SI{21}{\micro\meter}$ \\
        Flat Beam Laminarity Par., $\rm S_X,S_Y$  & 0.44, 1.4 \\
       \bottomrule
   \end{tabular}
   \label{tab:margins}
\end{table}
\section{Flat and Vortex Beam Matrices} \label{sec:matrices}
\begin{figure*}[!tbh]
    \centering
    \includegraphics*[width=\textwidth]{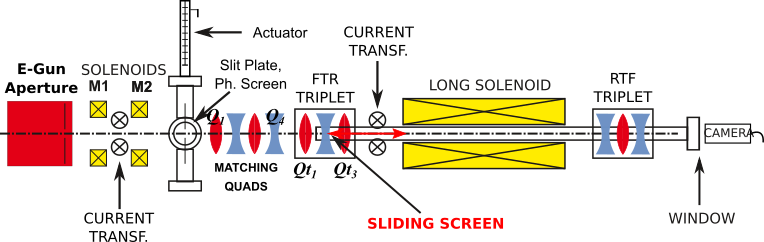}
\smallskip
    \caption{Schematics (not to scale) of the Long Solenoid Experiment (LSE) at the 
University of Maryland. FTR: Flat-to-Round, and RTF: Round-to-Flat transformers.}
    \label{fig:jacow_team}
\end{figure*}

The matrix representing a \textit{flat} beam with  ${\alpha _X} = 0 = {\alpha _Y}$, that is, at a beam waist, is given by
\begin{equation}
    {{\bf{\Sigma }}_{Flat}} = \left[ {\begin{array}{*{20}{c}}
{{\beta _L}{\varepsilon _X}}&0&0&0\\
0&{{{{\varepsilon _X}} \mathord{\left/
 {\vphantom {{{\varepsilon _X}} {{\beta _S}}}} \right.
 \kern-\nulldelimiterspace} {{\beta _L}}}}&0&0\\
0&0&{{\beta _L}{\varepsilon _Y}}&0\\
0&0&0&{{{{\varepsilon _Y}} \mathord{\left/
 {\vphantom {{{\varepsilon _Y}} {{\beta _L}}}} \right.
 \kern-\nulldelimiterspace} {{\beta _L}}}}
\end{array}} \right].
\end{equation}

\begin{widetext}
\begin{equation}
     {{\bf{\Sigma }}_{R}} = \left[ {\begin{array}{*{20}{c}}
{\frac{1}{2}{\beta _L}\left( {{\varepsilon _X} + {\varepsilon _Y}} \right)}&0&0&{\frac{1}{2}\left( {{\varepsilon _X} - {\varepsilon _Y}} \right)}\\
0&{\frac{1}{{2{\beta _L}}}\left( {{\varepsilon _X} + {\varepsilon _Y}} \right)}&{ - \frac{1}{2}\left( {{\varepsilon _X} - {\varepsilon _Y}} \right)}&0\\
0&{ - \frac{1}{2}\left( {{\varepsilon _X} - {\varepsilon _Y}} \right)}&{\frac{1}{2}{\beta _L}\left( {{\varepsilon _X} + {\varepsilon _Y}} \right)}&0\\
{\frac{1}{2}\left( {{\varepsilon _X} - {\varepsilon _Y}} \right)}&0&0&{\frac{1}{{2{\beta _L}}}\left( {{\varepsilon _X} + {\varepsilon _Y}} \right)}
\end{array}} \right].
\end{equation}
\end{widetext}

The matrix in Eq. (1) is propagated, via a similarity transformation, by the transport matrix of a symmetrical triplet of skew \textit{thin} quadrupoles into the matrix representing a round \textit{and vortex} beam, Eq. (2).

From Eq. (2), the 2RMS beam radius of the vortex beam at the output of the FTR is $\sqrt{\beta_L(\varepsilon_X + \varepsilon_Y)/2}$, while the normalized average angular momentum at the output  is $(\varepsilon_X - \varepsilon_Y)$. We emphasize that these results are valid for a zero-current beam. Space-charge effects will be discussed later.

\section{Lattice Design} \label{sec:lattice}
There are six main components in the LSE experiment: two short solenoids, a slit aperture plate, the four-quadrupole matching section, the skew quadrupole triplet, and the long solenoid. The function of the two short solenoids and aperture plate are described elsewhere \cite{PocherThesis2025,Pocher-etal25}.

\subsection{Symmetrical Skew Quadrupole Triplet}
The design starts with evaluations of the \textit{inverse} focal lengths of the FTR triplet quadrupoles \cite{Wolski2006}:
\begin{equation}
    d = \frac{{{\beta _L}}}{{2\sqrt {1 + \sqrt 2 } }},\,\,{q_1} = {q_3} =  - \frac{{\sqrt 2  + 1}}{{{\beta _L}}},\,\,{q_2} = \frac{{2\sqrt 2 }}{{{\beta _L}}}.
\end{equation}
In this geometry, $d$ is the distance between the outer \textit{thin} quadrupoles $Qt_1$, $Qt_3$ and the central one $Qt_2$ (Fig. 1). Furthermore, the flat beam is incident directly on the first skew quadrupole.

Under these conditions, the phase difference between betatron oscillations in the two transverse planes is $90^\circ$, resulting in a beam that is not only round but also obeys the ``vortex" condition  $xx' + yy' = 0$. In terms of the Courant-Snyder parameters \cite{Burov-Nagaitsev2000}, we need $\beta_1 = \beta_L = \beta_2$, $\alpha_1 = 0 =\alpha_2$, where the subscripts refer to the initial (1) and final values (2).

\begin{figure*}[!tbh]
    \centering
    \includegraphics*[width=\textwidth]{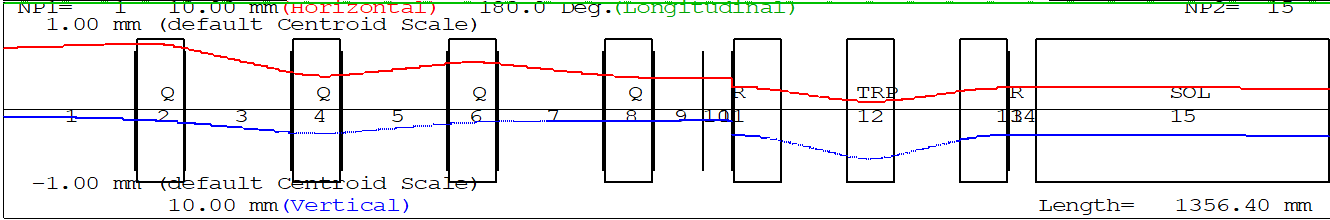}
\smallskip
    \caption{TRACE 3-D results (0.491 mA electron beam) for the four-quadrupole matching section followed by the skew triplet and the matched solenoid: horizontal (red) and vertical (blue) envelopes. See also text.}
    \label{fig:jacow_team}
\end{figure*}

Since Eqs. (3) are valid only for thin lenses and without input/output drifts, the first calculation involves optimization with \textit{ thick} quadrupoles and \textit{non-zero} input/output drifts. The air-core magnetic quadrupoles used are based on flexible printed-circuits and have an \textit{effective length} equal to $\SI{5.164}{cm}$; the input/output drifts in the triplet are $\SIlist{28.4}{mm}$. The optimization uses $d$, and hard top gradients $g_{\rm outer}$, and $g_{\rm inner}$ as matching variables to fit six elements of the sigma matrix in the TRACE 3-D code (match type MT = 11) \cite{TRACE3-D, PBOLab, Note}.

The six elements of the target sigma matrix are the 2RMS semi-axis beam dimensions in the two transverse planes, \textit{after space-charge correction}, the two elements related to $\alpha_{2x,y}=0$, and the two elements connected to the angular momentum. Specifically, $X_{max}=Y_{max}=R=2.3 \rm \ mm$, $\bf r_{12}=\rm 0=\bf r_{34}$, and $\bf r_{14}=\rm -0.824$, $\bf r_{23}=\rm 0.824$. The elements $\bf r_{ij}$ refer to the reduced sigma matrix in TRACE 3-D, $\bf r_{ij}\equiv \rm \Sigma_{ij}/\sqrt{\Sigma_{ii}\Sigma_{jj}}$.

Equally important for optimizing the triplet, the initial conditions include the emittances (Table I) and the $\beta$ parameters. The latter are corrected for space charge by using the smooth approximation. In this approximation \cite{Reiser2008}, the 2RMS radius in the matched solenoid is
\begin{equation}
    R = {\left[ {\frac{K}{{2{\kappa _0}}} + \sqrt {{{\left( {\frac{K}{{2{\kappa _0}}}} \right)}^2} + \frac{{{\varepsilon ^2}}}{{{\kappa _0}}}} } \right]^{{1 \mathord{\left/
 {\vphantom {1 2}} \right.
 \kern-\nulldelimiterspace} 2}}},
\end{equation}
\noindent where $\kappa_0^{-\frac{1}{2}}=\beta_L=0.319\, \rm m$ is the zero current $\beta$, and $\varepsilon=(\varepsilon_X+\varepsilon_Y)/2$. The space-charge corrected $\beta$ is $\kappa^{-\frac{1}{2}}$, with 
\begin{equation}
    \kappa = \kappa_0 - \frac{K}{R^2},
\end{equation}
\noindent so $\kappa^{-\frac{1}{2}}=0.413 \rm \ m$. This value applies to $\beta_1$ and $\beta_2$, the initial and final $\rm betas$ in the symmetrical triplet.

The results for $d$ and the guadrupole gradients are summarized in Table II. The spacing between quadrupole triplets is larger with space charge, reflecting the corrected value of $\beta$ from Eq. (5). Notice also that for zero current, the phase advance difference between $X$ and $Y$ planes is $90.0^\circ$, but $89.1^\circ$ for $0.49 \,\ \rm mA$. Thus, with the approach followed to include space charge, the vortex condition is not perfectly satisfied. Improvement may be possible if the rotation angle of the quadrupoles and their location are included in the optimization \cite{Dovlatyan-etal2022}. However, the experiment currently does not have the ability to vary the angles of the triplet quadrupoles.

\begin{table}[!hbt]
   \centering
   \caption{Results of Sigma-Matrix Optimization\\ for Symmetrical Triplet}
   \begin{tabular}{lcc}
       \toprule
       \textbf{Parameter}  & \textbf{Zero Current} & \textbf{0.49\,mA} \\
       \midrule
        Larmor Beta, $\beta_L$   & 0.319 m &  0.413 m \\
        Triplet spacing, $d$         & \SI{45.3}{mm}  & \SI{64.5}{mm} \\ 
        $Qt_{1,3}$ Grad., $g_{\rm outer}$   & \SI{-0.0430}{T/m} & \SI{-0.0355}{T/m} \\ 
        $Qt_2$ Grad., $g_{\rm inner}$    & +\SI{0.0545}{T/m} & +\SI{0.0463}{T/m} \\
       $X/Y$ Phase Adv. Diff.  & $90.0^\circ$ & $89.1^\circ$ \\
       \bottomrule
   \end{tabular}
   \label{tab:margins}
\end{table}

\begin{table}[!hbt]
   \centering
   \caption{Summary of Courant-Snyder Parameters}
   \begin{tabular}{lcc}
       \toprule
       \textbf{Lattice}  & \textbf{Initial} & \textbf{Final} \\
       \midrule
    Quadrupole Triplet   & $\alpha_{1x},\alpha_{1y}=0$ & $\alpha_{2x},\alpha_{2y}=0$  \\
         & $\beta_{1x},\beta_{1y}=\beta_L$  & $\beta_{2x},\beta_{2y}=\beta_L$ \\ 
        Matching Section   & $\alpha_{1x}=-0.658$ & $\alpha_{2x}=0$ \\ 
        & $\alpha_{1y}=-0.097$ & $\alpha_{2y}=0$ \\
        & $\beta_{1x}=\SI{1.495}{m}$ & $\beta_{2x}=\beta_L$ \\
        & $\beta_{1y}=\SI{0.149}{m}$ & $\beta_{2y}=\beta_L$ \\
       \bottomrule
   \end{tabular}
   \label{tab:margins}
\end{table}

\subsection{Matching Section}
The four-quadrupole matching section transforms a sheet beam from a 10:1 mm horizontal slit into the required flat beam. In this case, the optimization uses standard Courant-Snyder parameters (match type MT = 8 in TRACE 3-D) instead of sigma matrix elements directly.

The \textit{initial} emittances, and $\alpha$'s and $\beta$'s are derived from second moments obtained with the PIC code WARP \cite{WARP}. The \textit{target} Courant-Snyder parameters, on the other hand, are $\alpha_2=0$, $\beta_2=\beta_L$, as in Table II, for zero current and $\SI{0.49}{mA}$. Table III summarizes the Courant-Snyder initial and final values. The quadrupole spacing, center to center, is $\SI{16}{cm}$, and the distance from the slit to the center of the first matching quadrupole $Q_1$ is also $\SI{16}{cm}$. Tables IV and V contain the strengths of quadrupoles in the matching section and their location.

\begin{table}[!hbt]
   \centering
   \caption{Quadrupole Gradients of Matching Section \\After Courant-Snyder Optimization}
   \begin{tabular}{ccc}
       \toprule
       \textbf{Quadrupole}  & \textbf{Zero Current} & \textbf{0.49 \,\ \rm mA} \\
       \midrule
       $Q_1$   & \SI{-0.0193}{T/m}   &  \SI{-0.0188}{T/m} \\
       $Q_2$   & +\SI{0.0284}{}  & +\SI{0.0375}{} \\ 
       $Q_3$   & \SI{-0.00492}{} & \SI{-0.0224}{} \\
       $Q_4$   & \SI{-0.008761}{} & +\SI{0.00844}{} \\
       \bottomrule
   \end{tabular}
   \label{tab:margins}
\end{table}

\begin{table}[!hbt]
   \centering
   \caption{Quadrupole Locations After Optimization}
   \begin{tabular}{ccc}
       \toprule
       \textbf{Quadrupole}  & \textbf{Zero Current} & \textbf{0.49 \,\ \rm mA} \\
       \midrule
       10:1 mm Hor. Slit  & \SI{0.000}{m} & \SI{0.000}{m} \\
       $Q_1$   & \SI{0.160}{} & \SI{0.160}{} \\
       $Q_2$   & \SI{0.320}{} & \SI{0.320}{} \\ 
       $Q_3$   & \SI{0.480}{} & \SI{0.480}{} \\
       $Q_4$   & \SI{0.640}{} & \SI{0.640}{} \\
       $Qt_1$  & \SI{0.770}{} & \SI{0.770}{} \\
       $Qt_2$  & \SI{0.867}{} & \SI{0.886}{} \\
       $Qt_3$  & \SI{0.964}{} & \SI{1.002}{} \\
       15-G Sol. Front  & \SI{1.018}{} & \SI{1.056}{} \\
       \bottomrule
   \end{tabular}
   \label{tab:margins}
\end{table}

\begin{figure*}[!tbh]
    \centering
    \includegraphics*[width=\textwidth]{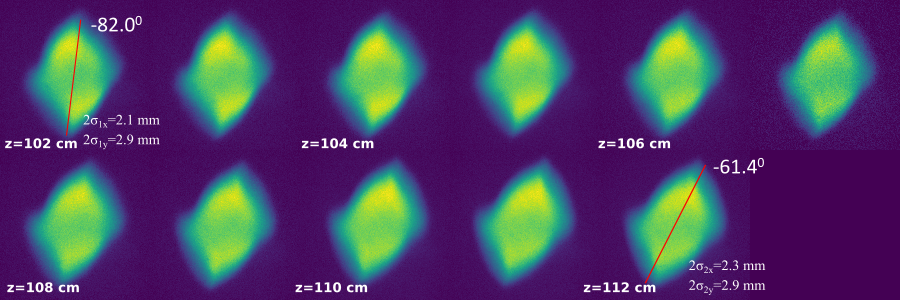}
\smallskip
    \caption{Beam pictures (with Veridis color map) taken after the first skew quadrupole triplet over 10 cm. The distance $z$ is measured from the slit plane. Notice the rotation angles as well as the 2RMS semi-axis dimensions for the first and last pictures. See also Fig. 1 and the text.}
    \label{fig:jacow_team}
\end{figure*}
\section{The experiment -measurement of beam angular momentum}
\label{experiment}
A detailed description of the apparatus  illustrated schematically in Fig. 1 will appear in a separate paper. This section covers only the measurement of angular momentum.

We employed the sliding phosphor screen to study the evolution of the beam after the first skew quadrupole triplet and before the long solenoid (Fig. 1). Figure 3 shows the results over 10 cm, starting near the last quadrupole in the triplet. The scales of the first and last pictures are close but not identical because of slight changes in focusing (the last picture at $z=112\, \rm cm$ is closer to the camera than the first one.) The beam is not round but seems reasonably matched with an average 2RMS radius of 2.5 mm, compared to 2.3 mm from theory, including space charge (see Eq. (4) and Table I).

Not having a round beam was actually convenient because we could more easily identify a symmetry axis. Analysis of the orientation angle with the standard code ImageJ yielded the numbers shown in Fig. 3: -82.0$^\circ$ for the first picture, and -61.4$^\circ$ for the last one. The angles are calculated relative to the beam centroid, so they are independent of position.

We use the following expression for calculation of the beam's average angular momentum \cite{Y.ESun-etal2004}:
\begin{equation}
  \left\langle {\bf{L}} \right\rangle  = {p_z}\frac{r_1 r_2\sin \theta }{D}{{\bf{\hat e}}_z},  
\end{equation}
\noindent where $p_z$ is the linear momentum, $\theta = 20.6^\circ$ (Fig. 3) is the rotation angle, $r_1=2\sigma_1,\, r_2=2\sigma_2$ are the 2RMS beam transverse dimensions at the start and end locations, $D=10\,\rm {cm}$ is the distance over which the rotation takes place, and $\bf{\hat e}_z$ is a unit vector in the $z$-direction. From Fig. 3, we have $r_1=2.51\,\rm {mm}$, and $r_2=2.61\,\rm {mm}$. Therefore, the average, \textit{normalized} angular momentum of the beam is
\begin{equation}
\frac{\abs{\left\langle {\bf{L}} \right\rangle }}{{{p_z}}} = 23\,\,{\rm{\mu m,}}
\end{equation}
\noindent which is close to the emittance difference $\varepsilon_X - \varepsilon_Y = 21\, \mu m$, from simulations with WARP (Table~I).

Alternatively, we can do the calculation of normalized angular momentum by using $L=I\omega=I\theta/T$, with $I=(1/2)Mr^2$ (moment of inertia) and $D=T\beta c$. With a 2RMS $r=2.55\, \rm mm$, we obtain $\abs{\left\langle \bf{L}\right\rangle}=12\,\mu \rm{m}$, or about half of the result in Eq. (7). Apparently, the moment of inertia $I$ is underestimated mostly because of the ``hot" spots at the tips of the diamond-shaped beams (Fig. 3).
\section{discussion}
\label{discussion}
An important issue to be addressed in this work is the reason for the diamond, instead of circular, shape of the beam following the symmetrical skew-quadrupole triplet (Fig. 3). First, the generation of a flat beam in our experiments is unlike the production of these beams in other, high-energy, experiments at Fermilab \cite{Y.ESun-etal2004} and AWA at Argonne National Lab \cite{kim-etal2025}. In those experiments the opposite transformation was realized, i.e., a RTF or vortex-to-flat. 

In our case case, by contrast, the flat beam ultimately originates at a narrow rectangular slit. As we described above, this ``slit beam" is transformed by the 4-quadrupole matching section into the flat beam with the right parameters going into the FTR skew-quadrupole triplet. But the entire 7-quadrupole optics is also an imaging system that includes \textit{beam rotation}. Thus, an initially rectangular beam distribution is rotated as if acted on by a solenoidal lens, resulting in the diamond-shaped beam. We have verified this by doing single- particle tracking using the \textit{transport matrix} obtained from TRACE 3-D for the matching section plus skew-quadrupole triplet (not the similarity transformation of the sigma matrix). However, PIC simulations with the WARP code already do this from first principles, including space charge, instead of matrix optics. (Details of these simulations will be presented elsewhere.) It would be better yet to do an experimental test or PIC simulation of transporting the beam \textit{after the second skew-quadrupole triplet} with the addition of the ``reverse" 4-quadrupole matching section (not shown in Fig. 1) to see how close the original rectangular distribution is recovered. Naturally, the less-than-perfect matching and effects from space charge will distort the final beam distribution.

Another interesting question is the effect of space charge on the vortex condition. The target sigma matrix, which contains terms related to angular-momentum in the off-axis elements, is based on single-particle theory. But the (normalized) angular-momentum term in the sigma matrix for the vortex beam [$\boldsymbol{\Sigma_R}$, Eq. (2)] is just the difference in the emittances, $\varepsilon_X - \varepsilon_Y$, which is independent of space charge. Naturally, emittance growth from non-linear effects could affect the vortex condition. For example, it is feasible that the vertical emittance is more impacted by these effects. However, the measured average normalized angular momentum of the beam (Eq. (7)) agrees well with theory, indicating no significant change in $\varepsilon_Y$, the vertical emittance.

Unlike the angular momentum, the beam size at the output of the FTR (and entrance to the solenoid) is clearly modified by direct space charge: a 14\% increase relative to the zero-current case. The effect can be easily calculated using the smooth approximation, Eq. (4), \cite{Reiser2008}, which also leads to a correction of the target Larmor $\beta$, ($\beta_L$), as shown in Table II. This correction is \textit{ad hoc}, but appears to work, at least within the K-V framework of the space-charge model implicit in TRACE 3-D \cite{TRACE3-D}.

Another related issue is the matching of the vortex beam into the solenoid, which we have studied before under different optics parameters and space charge \cite{Dovlatyan-etal2022}. TRACE 3-D uses a hard-edge solenoid in the laboratory frame, but the actual matching is complicated by the solenoid location relative to the last skew quadrupole ($Qt_3$), the solenoid fringe fields, and effects from a non K-V particle distribution.

At the time of writing, we are in the process of adding the second skew quadrupole triplet for the inverse or RTF transformation, as shown schematically in Fig. 1.

\section{summary and conclusions}
\label{concl.}
We have used a straightforward approach for the successful design of a symmetrical FTR based on the standard Courant-Snyder parametrization of the optics. The design is aided by matching optimization with the TRACE 3-D sigma (beam) matrix code, including direct space-charge effects. Because of the smaller emittance in the vertical $Y$ direction, the flat beam is space-charge dominated only in that direction, as characterized by a laminarity parameter $S_Y > 1$ (last row in Table I). This asymmetry makes beam matching in the FTR more difficult when compared with the ideal zero-current case.
The measurements of average beam 2RMS dimensions and angular momentum of the beam after the skew-quadrupole triplet agree well with theory, showing that we obtain a vortex, though not round, beam. 

Additional work will involve improving the matching into the long solenoid and the use of a second symmetrical skew-quadrupole triplet for the inverse, vortex-to-flat transformation.
\section*{Acknowledgements} \label{sec:acknowledgements}
    We thank Dorothea Brosius for help with typesetting this paper. We also acknowledge the high quality and timely machining of key components for our experiment by Nolan Ballew and his students in the machine shop at the Institute for Research in Electronics and Applied Physics, University of Maryland. This work is supported by the U.S. Department of Energy, Office of High Energy and Nuclear Physics, under contract number DE-SC0022009.

\appendix*


\begin{thebibliography}{0}%
\makeatletter
\providecommand \@ifxundefined [1]{%
 \@ifx{#1\undefined}
}%
\providecommand \@ifnum [1]{%
 \ifnum #1\expandafter \@firstoftwo
 \else \expandafter \@secondoftwo
 \fi
}%
\providecommand \@ifx [1]{%
 \ifx #1\expandafter \@firstoftwo
 \else \expandafter \@secondoftwo
 \fi
}%
\providecommand \natexlab [1]{#1}%
\providecommand \enquote  [1]{``#1''}%
\providecommand \bibnamefont  [1]{#1}%
\providecommand \bibfnamefont [1]{#1}%
\providecommand \citenamefont [1]{#1}%
\providecommand \href@noop [0]{\@secondoftwo}%
\providecommand \href [0]{\begingroup \@sanitize@url \@href}%
\providecommand \@href[1]{\@@startlink{#1}\@@href}%
\providecommand \@@href[1]{\endgroup#1\@@endlink}%
\providecommand \@sanitize@url [0]{\catcode `\\12\catcode `\$12\catcode `\&12\catcode `\#12\catcode `\^12\catcode `\_12\catcode `\%12\relax}%
\providecommand \@@startlink[1]{}%
\providecommand \@@endlink[0]{}%
\providecommand \url  [0]{\begingroup\@sanitize@url \@url }%
\providecommand \@url [1]{\endgroup\@href {#1}{\urlprefix }}%
\providecommand \urlprefix  [0]{URL }%
\providecommand \Eprint [0]{\href }%
\providecommand \doibase [0]{http://dx.doi.org/}%
\providecommand \selectlanguage [0]{\@gobble}%
\providecommand \bibinfo  [0]{\@secondoftwo}%
\providecommand \bibfield  [0]{\@secondoftwo}%
\providecommand \translation [1]{[#1]}%
\providecommand \BibitemOpen [0]{}%
\providecommand \bibitemStop [0]{}%
\providecommand \bibitemNoStop [0]{.\EOS\space}%
\providecommand \EOS [0]{\spacefactor3000\relax}%
\providecommand \BibitemShut  [1]{\csname bibitem#1\endcsname}%
\let\auto@bib@innerbib\@empty
\end{thebibliography}%


\begin{thebibliography}{99}

\bibitem{bernal-etal25}
S. Bernal, D. Abell, B. Beaudoin, I. Haber, L. Pocher,
D. Sutter, S. Wang, T. Antonsen, and P. G. O’Shea, ``Design of Flat-to-Round (Vortex) Beam Adapter with
Strong Space Charge", North American Particle Accelerator Conference (NAPAC2025), Sacrameto, CA, TUPO28, p. 414.

\bibitem{Burov-Danilov1998}
	A. V. Burov and V. V. Danilov, ``An Insertion to eliminate horizontal temperature of high-energy electron beam", Fermi National Accelerator Laboratory (FNAL), Batavia, IL, USA, Rep. FERMILAB TM-2043, Mar. 1998.

\bibitem{Reiser2008}
        M. Reiser, \textit{Theory and Design of Charged Particle Beams}, 2nd Ed., Weinheim, Germany: Wiley-VCH, 2008. See Eqs. (5.219a-b) for the coupled K-V envelope equations, and Eq. (4.112), with $R''=0$, for the smooth approximation in the solenoid.

\bibitem{PocherThesis2025}
		L. Pocher, PhD. Thesis, University of Maryland,
        College Park, MD, USA, 2025.

\bibitem{Pocher-etal25}
Liam A. Pocher, Shiyi Wang, Kevin L. Hermstein, Brian L. Beaudoin, Dan T. Abell, Thomas M. Antonsen, Irving Haber, and Patrick G. O'Shea, ``Investigating beam dynamics with measurement-driven initialization", Phys. Plasmas 32, 103106 (2025),
\url{https://doi.org/10.1063/5.0280429}

\bibitem{Wolski2006}
    A. Wolski, ``Alternative approach to general coupled linear optics", \emph{Phys. Rev. Spec. Top. Accel Beams}, vol. 9, p. 024001, 2006. \doi{10.1103/PhysRevSTAB.9.024001}

\bibitem{Burov-Nagaitsev2000}
	A. V. Burov and S. Nagaitsev, ``Courant-Snyder parameters of beam adapters", Fermi National Accelerator Laboratory (FNAL), Batavia, IL, USA, Rep. FERMILAB TM-2114, Jun.~2000.

\bibitem{TRACE3-D}
        K. R. Crandall and D. P. Rusthoi, ``TRACE 3-D documentation'', Los Alamos
        National Laboratory, Los Alamos, NM, USA, Rep. LA-UR-97-886, May 1997.

\bibitem{PBOLab}
        PBO Lab (Particle Beam Optics Laboratory) User Manual, G. H. Gillespie Associates, Inc.; distributed by AccelSoft, Inc., Del Mar, CA, USA, 1997.

\bibitem{Note}
        Free Windows versions of TRACE 2-D, 3-D are no longer available from Los Alamos National Laboratory. However, the codes, examples and manual can be downloaded from \\
        \url{https://terpconnect.umd.edu/~sabern/SPASE/Appendix\%20B/}

\bibitem{Dovlatyan-etal2022}
    L. Dovlatyan, B. L. Beaudoin, S. Bernal, I.~Haber, D. Sutter, and T. M. Antonsen Jr.,
    ``Optimization of flat to round transformers with self-fields using adjoint techniques", \emph{Phys. Rev. Spec. Top. Accel. Beams}, vol. 25, p. 044002, 022.
 \doi{10.1103/PhysRevAccelBeams.25.044002}

\bibitem{WARP}
A. Friedman, R. H. Cohen, D. P. Grote, S. M. Lund, W. M. Sharp, J-L Vay, I. Haber, and R. A. Kishek, ``Computational methods in the warp code framework for kinetic simulations of
particle beams and plasmas", IEEE Trans. Plasma Sci. 42 1321, May 2014.
\doi{10.1109/TPS.2014.2308546}

\bibitem{Y.ESun-etal2004}
    Y.-E Sun, P. Piot, K.-J. Kim, N. Barov, S. Lidia, J. Santucci, R. Tikhoplav, and J. Wennerberg,
    ``Generation of angular-momentum-dominated electron beams from a photoinjector", \emph{Phys. Rev. Spec. Top. Accel. Beams}, vol. 7, p. 123501.
\doi{10.1103/PhysRevSTAB.7.123501}

\bibitem{kim-etal2025}
Seongyeol Kim, Philippe Piot, Gongxiaohui Chen, Scott Doran, Wanming Liu ,
Charles Whiteford, Eric Wisniewski, and John Power, ``Experimental demonstration of cascaded round-to-flat and flat-to-round beam transformations", Nuclear Instruments and Methods in Physics Research A 1072 (2025) 170206, 
\doi.org/10.1016/j.nima.2025.170206.

\end{thebibliography}
\end{document}